\documentclass[11pt]{article}
\usepackage[margin=1in]{geometry}
\usepackage[T1]{fontenc}
\usepackage{lmodern}
\usepackage{microtype}
\usepackage{amsmath,amssymb,amsthm}
\usepackage[tableposition=top]{caption}
\usepackage[colorlinks=true,linkcolor=blue,citecolor=blue,urlcolor=blue]{hyperref}
\usepackage{cleveref}

\renewcommand{\emph}[1]{\textbf{\textit{#1}}}

\theoremstyle{plain}
\newtheorem{theorem}{Theorem}[section]
\newtheorem{lemma}[theorem]{Lemma}
\newtheorem{proposition}[theorem]{Proposition}

\theoremstyle{definition}

\newcommand{\F}{\mathbb F}
\newcommand{\E}{\mathbb E}

\newcommand{\calS}{\mathcal S}
\newcommand{\calP}{\mathcal P}
\newcommand{\calL}{\mathcal L}
\newcommand{\calA}{\mathcal A}

\newcommand{\ent}{\mathrm{ent}}
\newcommand{\fp}{\operatorname{fp}}

\newcommand{\vecx}{\mathbf x}
\newcommand{\vecy}{\mathbf y}
\newcommand{\vece}{\mathbf e}
\begin{document}

\title{A Polynomial Randomized--Deterministic Space Separation for Streaming Graph Isomorphism}

\author{Yi-An Chen\thanks{National Tsing Hua University}
\and Tsun-Ming Cheung\footnotemark[1]
\and Yu Hsiang\thanks{National Taiwan University}
\and Meng-Tsung Tsai\thanks{Academia Sinica}}
\date{}

\maketitle

\begin{abstract}
We prove a polynomial separation between randomized and deterministic streaming algorithms for graph isomorphism. Given the edge streams of two $n$-vertex graphs, a randomized single-pass algorithm uses $O(n^{3/2}\log n)$ bits of space and, with probability at least $2/3$, outputs a bijection witnessing an isomorphism if one exists
and reports \textsc{No} otherwise. In contrast, every deterministic \(p\)-pass algorithm requires \(\Omega(n^2/p)\) bits of space. Thus, even with a constant number of passes, deterministic algorithms require at least a factor of \(\Omega(\sqrt n/\log n)\) more space than our randomized single-pass algorithm.
\end{abstract}

\section{Introduction}
\label{sec:introduction}

We study whether two simple undirected graphs are isomorphic when their edge updates arrive in a single stream. The stream allows both insertions and deletions and may arbitrarily interleave updates to the two graphs. For two $n$-vertex graphs, any deterministic algorithm making a constant number of passes requires $\Omega(n^2)$ bits of space, even if the stream contains only insertions. Our randomized algorithm makes a single pass and uses $O(n^{3/2}\log n)$ bits of space. Thus, randomization yields a polynomial space separation of $\Omega(\sqrt{n}/\log n)$ for constant-pass algorithms.

We consider two standard edge-streaming models for simple graphs. Both graphs, denoted by $G$ and $H$, start empty on the fixed vertex set $[n]=\{1,\ldots,n\}$, and the algorithm is given $n$ before the stream begins. Each update specifies which graph it modifies. The \emph{insertion-only} model permits only edge insertions, whereas the \emph{turnstile} model~\cite{Muthukrishnan05} permits both edge insertions and deletions. In both models, an insertion adds an edge not currently present in the specified graph; in the turnstile model, a deletion removes an edge currently present in that graph.

The stream is fixed before the algorithm starts, independently of its random choices. A $p$-pass algorithm scans the stream $p$ times, always in the same arrival order. After its last pass, the algorithm decides whether the final graphs $G$ and $H$ are isomorphic, that is, whether there is a bijection $\pi:[n]\to[n]$ such that $\{u,v\}\in E(G)$ if and only if $\{\pi(u),\pi(v)\}\in E(H)$ for every pair of distinct vertices $u,v\in[n]$. With probability at least $2/3$, our algorithm outputs a bijection witnessing the isomorphism if one exists and reports \textsc{No} otherwise.

Our main results are as follows.

\begin{theorem}
Let $G$ and $H$ be two simple undirected graphs on $[n]$ whose edge updates are arbitrarily interleaved in a single stream.
\begin{enumerate}
\item In the turnstile model, there is a randomized one-pass algorithm that uses $O(n^{3/2}\log n)$ bits of space. With probability at least $2/3$, if $G$ and $H$ are isomorphic, it outputs a bijection $\pi:[n]\to[n]$ such that $\{u,v\}\in E(G)$ if and only if $\{\pi(u),\pi(v)\}\in E(H)$ for all distinct $u,v\in[n]$; otherwise, it reports \textsc{No}.
\item In the insertion-only model, for every integer $p\ge 1$, any deterministic $p$-pass algorithm that decides whether $G$ and $H$ are isomorphic requires $\Omega(n^2/p)$ bits of space in the worst case.
\end{enumerate}
\end{theorem}

Levi and Medina~\cite{LeviM20} give a single-pass algorithm using $O(n\log n)$ bits of space when one graph is streamed and the other is available in read-only memory. Their algorithm compares a fingerprint of the streamed graph with fingerprints of all relabelings of the read-only graph. In our setting, neither graph is available after the pass. The challenge is to test candidate relabelings using only the information retained from the stream.

\subsection{Other Variants of Graph Isomorphism}

One can extend our one-pass $O(n^{3/2}\log n)$-bit bound to directed graphs
and to graphs with a fixed number of edge colors. Miller~\cite[Theorem~1]{Miller79}
gives a classical reduction from directed to undirected graph isomorphism.
To keep the number of vertices linear, one can instead replace each vertex
by a three-vertex path, marking its out-port and in-port by attaching one
and two leaves, respectively. Each arc becomes an edge from the out-port
of its tail to the in-port of its head. For edge-colored graphs, one can
use the layered construction of McKay and Piperno~\cite[Section~14]{McKayPiperno25}
and encode each layer by attaching a distinct number of leaves, at least
two, to each vertex in that layer. Both constructions use $O(n)$ vertices
and generate $O(1)$ updates per input update.

One can also count the isomorphisms between two graphs exactly in one pass
with probability at least $2/3$ using $O(n^{3/2}\log^2 n)$ bits.
The automorphism tests in Mathon's reduction~\cite{Mathon79} differ only
in their vertex markings. Thus the same sketches can be reused across
tests by adding the corresponding marking edges after the pass.
The extra logarithmic factor comes from amplifying the tests so that
all answers are correct simultaneously.

\subsection{Graph Isomorphism for Special Graph Classes}

For single-pass algorithms in the insertion-only model, the polynomial
space separation for general graph isomorphism does not occur under
either of the following restrictions.

Suppose that at least one of the two streamed graphs is a tree.
A deterministic algorithm uses $O(n\log n)$ bits by storing the edges
of both graphs and rejecting as soon as either has more than $n-1$
edges. The $\Omega(n)$-bit lower bound for randomized single-pass
algorithms follows from Kapralov et al.~\cite[Theorem~9]{KapralovMTWZ22}
by taking one input to be a fixed complete binary tree. Thus
randomization can save at most a logarithmic factor in space.

Now suppose that both streamed graphs are $2$-regular. Storing both
edge sets again gives an $O(n\log n)$-bit deterministic algorithm.
The matching $\Omega(n\log n)$-bit lower bound for randomized
single-pass algorithms follows from Oostveen and
van Leeuwen~\cite[Theorem~39]{OostveenL24}, since a $2$-regular graph
on $n$ vertices is connected if and only if it is isomorphic to the $n$-cycle $C_n$.
Thus the single-pass space complexity is $\Theta(n\log n)$ with
or without randomization.

\subsection{Technical Overview}
\label{sec:overview}
Our randomized algorithm starts from two classical ideas. Babai, Erd\H{o}s, and Selkow~\cite{BabaiES80} distinguish the vertices of a graph by their adjacency to a few vertices that have been identified individually. Practical isomorphism solvers combine this idea with backtracking over the choice of these vertices~\cite{McKayP14}. Fischer and Matsliah~\cite{FischerM08} test isomorphism of two unknown graphs by sampling vertices in both graphs, so that an isomorphism maps a few sampled vertices of \(G\) to sampled vertices of \(H\). Onak and Sun~\cite{OnakSun18} subsequently improved the query
complexity of graph isomorphism testing in this setting. We take samples of about \(2n^{3/4}\) vertices in both graphs. By the birthday paradox, an isomorphism \(\phi\) then maps about \(4\sqrt n\) sampled vertices \(g\) of \(G\) to sampled vertices \(\phi(g)\) of \(H\). Since \(\phi\) is unknown, the algorithm enumerates \emph{guesses}, which are bijections from a set of sampled vertices of \(G\) to a set of sampled vertices of \(H\). A guess \emph{agrees} with \(\phi\) if it consists of exactly these pairs \((g,\phi(g))\), and we call the pairs of a guess \emph{anchors}. For every anchor \((g,h)\), we split the vertices of \(G\) according to their adjacency to \(g\) and the vertices of \(H\) according to their adjacency to \(h\). The algorithm repeats this in several rounds, and each round takes new samples and makes a new guess. Over the rounds, every vertex obtains a \emph{color} that records how it was split, and a \emph{class} is the set of vertices of one graph with a common color. Since both graphs are split by the same rules, \(\phi\) maps every vertex to a vertex with the same color if all guesses agree with \(\phi\). In the end, we choose a candidate bijection that preserves colors and verify it.

\paragraph{Sparse differences.}
We view each graph as its adjacency matrix, so that every vertex has a row and a column. Storing the adjacency between all vertices and a sample of \(n^{3/4}\) vertices costs \(n^{7/4}\) bits. However, if all guesses agree with \(\phi\), then with high probability, two vertices that still share a color after a round with sample size \(b\) differ in only \(\tilde O(n^2/b^2)\) columns, where $\tilde{O}$ suppresses polylogarithmic factors in $n$, since the roughly \(b^2/n\) anchors of that round are likely to separate two vertices that differ in more columns. Hence, in a next round with sample size at most \(2b\), the rows of a class restricted to the columns of the sample differ in only \(\tilde O(n/b)\) of these columns, and such differences can be recovered from polynomial fingerprints~\cite{KarpR87} of \(\tilde O(n/b)\) bits. We therefore start with a sample of \(t=\lceil\sqrt n\,\rceil\lceil\log n\rceil\) vertices, whose adjacency bits we store directly, and double the sample size in each round until it reaches about \(2n^{3/4}\). The costs per vertex are dominated by a geometric series, which sums to \(O(t)\) bits.

\paragraph{Guessing and settling.}
To bound the number of enumerated sequences of guesses, we give every guess a \emph{charge}, which is the negative logarithm of its probability under uniformly random bijections between the classes of \(G\) and \(H\) with the same color, and we enumerate only the sequences of total charge at most \(B\). For a fixed number of rounds, the probabilities of all sequences of guesses sum to at most one, so at most \(2^B\) of them have total charge at most \(B\). The guesses that agree with \(\phi\) have a small charge if few vertices remain in large classes. This fails, for example, if a graph contains many vertices with identical neighborhoods, which no anchor can separate. Instead, we \emph{settle} a large set of vertices of a class in which every row agrees with the majority of the set in all but a few columns. That is, the algorithm stops splitting these vertices and no longer guesses their images. Since their rows may still differ, the algorithm removes edges to make these rows identical, and the candidate bijection must preserve the removed edges. An entropy argument, together with the fact that the anchors act as random columns, bounds the expected charge of the guesses that agree with \(\phi\) by \(O(t)\), so \(B=O(t)\) suffices.

\paragraph{Recovering row differences.}
Settling and removal need the rows of a class, except for the values of constant columns. Since fingerprints are linear, the algorithm can recover the difference of two rows from their fingerprints if the difference belongs to a list of \(2^{O(t)}\) vectors that is known in advance, and then a fingerprint of \(O(t)\) bits per vertex suffices. For classes of polylogarithmic size, the rows of a settled set differ in \(O(\sqrt n)\) columns, which gives such a list. In larger classes, the rows of a settled set may differ in more columns, and the list of all such vectors becomes too long. For these classes, a further sketch, called the \emph{census}, estimates how often each column takes its less frequent value. After replacing each estimate below \(1/n\) by \(1/n\), we include a difference in the list only if the product of the resulting estimates over the differing columns is at least \(2^{-O(t)}\). Finally, using polynomial matrix fingerprinting~\cite{CormodeHickey18}, a variant of Freivalds' technique~\cite{Freivalds77} verifies all \(2^{O(t)}\) candidates with \(O(t)\) bits per vertex. All sketches are linear, so the algorithm works in the turnstile model, and the total space is \(O(nt)=O(n^{3/2}\log n)\).

\subsection{Paper Organization}

\Cref{sec:preliminaries} introduces notation and our conventions
for error probability and space usage.
\Cref{sec:deterministic-lower-bound} proves the deterministic space lower bound.
\Cref{sec:upper} presents the randomized one-pass algorithm. We first describe
and analyze the algorithm assuming full access to both graphs, and then
show how to implement it using linear sketches.
\section{Preliminaries}
\label{sec:preliminaries}

\paragraph{Notation.}
For a positive integer \(n\), we write \([n] = \{1,\ldots, n\}\). All logarithms are to base~\(2\) unless specified.
We consider two simple undirected graphs \(G=([n], E(G))\) and \(H=([n], E(H))\) where \(n\ge 2\) is given.
We also use \(G\) and \(H\) for their adjacency matrices, with \(G[u, \cdot]\) and \(H[u, \cdot]\) denoting their respective \(u\)th rows. We write \(G\cong H\) if there is a permutation \(\pi\) of \([n]\) such that \(G[u, v]=H[\pi(u), \pi(v)]\) for all \(u, v\in [n]\).

A randomized graph isomorphism algorithm has an error at most \(\delta\) if, for every fixed graph stream, with probability at least \(1-\delta\) over its private randomness, it outputs an isomorphism from \(G\) to \(H\) if \(G\cong H\) and reports \textsc{No} otherwise. A deterministic algorithm must be correct on every graph stream. All space bounds are measured in bits, including initialization and postprocessing.
\section{Deterministic Lower Bound}
\label{sec:deterministic-lower-bound}

The space bound below follows from the deterministic communication
lower bound for graph isomorphism proved by Chakraborty et al.%
~\cite[Theorem~1.9]{ChakrabortyGMS21}.
We give a direct proof via equality.

\begin{proposition}\label{prop:det-lb}
Every deterministic $p$-pass streaming algorithm for graph isomorphism
on two $n$-vertex graphs requires $\Omega(n^2/p)$ bits of space.
\end{proposition}

\begin{proof}
Let $\mathcal F$ consist of exactly one representative of each isomorphism class
of graphs on $[n]$. Since each class contains at most $n!$ labeled
graphs, $|\mathcal F| \ge 2^{\binom{n}{2}}/n!$.

We reduce the two-party equality problem on $\mathcal F$ to streaming
graph isomorphism. Given $G,H\in\mathcal F$, Alice and Bob simulate
an $s$-bit streaming algorithm on the stream consisting of all edges
of $G$ followed by all edges of $H$. On each pass, Alice processes
$G$ and sends the memory state to Bob, who processes $H$ and returns
the state only if another pass is needed. Since $G\cong H$ if and
only if $G=H$, this decides equality using at most $(2p-1)s$ bits
of communication.

A deterministic equality protocol needs distinct transcripts on all
diagonal inputs: if $(G,G)$ and $(H,H)$ had the same transcript for
distinct $G,H\in\mathcal F$, then $(G,H)$ would have that transcript
as well and would be accepted. Hence $(2p-1)s \ge \log|\mathcal F| \ge \binom{n}{2}-\log(n!) = \Omega(n^2),$ so $s=\Omega(n^2/p)$.
\end{proof}
\section{Randomized One-Pass Algorithm}
\label{sec:upper}

In this section, we prove the following randomized upper bound for graph isomorphism.

\begin{theorem}
\label{thm:upper}
There is a randomized one-pass algorithm in the turnstile model that
uses $O(n^{3/2}\log n)$ bits of space. With probability at least $2/3$,
it outputs an isomorphism from $G$ to $H$ if one exists and reports
\textsc{No} otherwise.

\end{theorem}

Following the plan of~\Cref{sec:overview}, we describe the algorithm in~\Cref{sec:upper-algorithm} as if it had full access to \(G\) and \(H\), analyze it in~\Cref{sec:upper-analysis}, and implement it in one pass in~\Cref{sec:upper-streaming}. We assume that \(n\) is sufficiently large, since smaller graphs can be stored explicitly. Throughout this section, let \(t=\lceil \sqrt n\rceil\lceil\log n\rceil\).

\subsection{The Algorithm}
\label{sec:upper-algorithm}

For each graph \(X\in \{G, H\}\), the algorithm keeps a \emph{residual matrix} \(\hat X\), which initially equals \(X\) and whose entries are only ever replaced by zero. Every vertex of each graph has a color, which is a finite sequence, and a \emph{status}, which is \emph{unfinished} or \emph{settled}. Initially, all vertices are unfinished and have empty color. The algorithm changes colors only by appending entries, and settled vertices stay settled. We show after the description of the steps that all vertices of a class have the same status, and we call a class unfinished or settled accordingly.

The colors are computed by the same rules in both graphs, so that they can be compared between the graphs. \Cref{lem:true-branch} shows that an isomorphism that agrees with the guesses of the algorithm maps every vertex to a vertex with the same color. Whenever colors change, the algorithm performs a \emph{multiplicity check}, which tests whether every color is held by equally many vertices of \(G\) and \(H\). If the test fails, no isomorphism agrees with the current guesses, so the algorithm discards them and continues with the next sequence of guesses in the enumeration described below.

Let \(m=\lceil 2n^{3/4}\rceil\). The algorithm runs in rounds, numbered from \(0\), followed by a terminal step. Round \(i\) has \emph{sample size} \(b_i=\min\{2^it, m\}\). The rounds with \(b_i<m\) are the \emph{warm-up rounds}, and they are followed by \(2\lceil\log n\rceil\) \emph{main rounds} of sample size \(m\). Let \(R\) be the total number of rounds. Since \(2^it\ge m\) for \(i\ge \lceil\log n\rceil\), there are at most \(\lceil\log n\rceil\) warm-up rounds, so \(R\le 3\lceil \log n\rceil\). Before anything else, the algorithm independently draws uniformly random sets \(S_i^G, S_i^H\subseteq [n]\) of size \(b_i\) for every round \(i\). These are its only random choices. Each round consists of four steps, and the last two are performed only in main rounds.
\begin{enumerate}
    \item 
    In the \emph{guessing step} of round \(i\), the algorithm chooses a \emph{guess} \(\pi_i\), which is a bijection from a set of unfinished vertices of \(S_i^G\) to a set of unfinished vertices of \(S_i^H\) that maps every vertex to a vertex with the same color. For an unfinished class \(C\) of \(G\), let \(C'\) be the class of \(H\) with the same color, which has size \(|C|\) by the multiplicity check. Let \(\omega_C\) be the probability that a uniformly random bijection from \(C\) to \(C'\) agrees with \(\pi_i\) on \(C\) and maps every other vertex of \(S_i^G\cap C\) outside \(S_i^H\). The charge of the guess is \(\lceil-\log \prod_C\omega_C\rceil\), which is infinite if some \(\omega_C\) is zero.

    \item
    In the \emph{refinement step}, the anchors are the pairs \((g, \pi_i(g))\), ordered by \(g\), followed by one \emph{synthetic} anchor for every settled color that occurs in both samples, ordered by color. A synthetic anchor consists of the smallest vertices of \(S_i^G\) and of \(S_i^H\) with its color. For every anchor \((g, h)\) in this order, the algorithm appends one entry to the color of every unfinished vertex \(u\) of \(G\), which is \(\hat G[u, g]\) if column \(g\) is not constant on the class of \(u\), and the symbol \(*\) otherwise. For \(H\), it uses \(\hat H\) and \(h\) instead. Then it performs the multiplicity check. Because of the symbol \(*\), the new colors within a class depend only on the differences between the rows of its vertices.

    \item 
    In the \emph{settling step}, consider an unfinished class \(C\) of size \(c\) in a graph \(X\). For \(S\subseteq C, u\in S\), and a column \(j\in [n]\), let \(a_j(u, S)\) be the number of vertices \(v\in S\) with \(\hat X[v, j]=\hat X[u, j]\). The \emph{score} of \(u\) in \(S\) is
    \[
    f_C(u, S)=\sum_{j\in [n]:a_j(u, S)\le c/2} \log\frac{c}{a_j(u, S)}.
    \]
    The class \(C\) is \emph{small} if \(c\le \lceil \log n\rceil ^8\) and \emph{large} otherwise. Let \(\tau_c=\lceil \sqrt n\rceil\) if \(C\) is small and \(\tau_c=\lceil \sqrt n\rceil\log (2c)\) if \(C\) is large. A set \(S\subseteq C\) is \emph{feasible} if \(|S|\ge 3c/4\) and \(f_C(u, S)\le \tau_c\) for all \(u\in S\). Thus, in a feasible set, every row agrees with the majority of the set in all but a few columns, where an entry shared by fewer rows contributes more. By~\Cref{lem:settling}, a class with a feasible subset has a unique largest one. For every unfinished class of both graphs that has a feasible subset, the algorithm settles its largest feasible subset. It appends one entry to the color of every vertex that was unfinished before this step, which indicates whether the vertex was settled in this step, and performs the multiplicity check.

    \item 
    In the \emph{removal step}, the algorithm partitions the vertices of each graph into \emph{parts}. Every settled class is a part, and every unfinished vertex forms a part by itself. For parts \(P\) and \(P'\), not necessarily distinct, the \emph{block} \(\hat X[P, P']\) is the submatrix with rows \(P\) and columns \(P'\). The algorithm replaces every nonconstant block by a zero block, which removes the edges of \(\hat X\) in these blocks. Finally, it appends one entry to the color of every unfinished vertex \(u\), which is the sorted list of the colors of the newly settled classes \(P\) for which \(\hat X[\{u\}, P]\) was replaced, and performs the multiplicity check.
\end{enumerate}

Every step appends the same number of entries to the colors of all unfinished vertices and does not change the colors of the settled vertices. Moreover, in the settling step, the newly settled vertices of a class receive a different entry from the vertices of the class that remain unfinished. Hence two vertices with different colors never get the same color later, so classes only split, and all vertices of a class have the same status.

After a removal step, every block between two parts is constant, and later removal steps only replace nonconstant blocks. Hence all vertices of a settled class have identical rows, and at the beginning of every round, the block between an unfinished vertex and a settled class is constant. Thus the vertices of a settled class are interchangeable, and each synthetic anchor represents its whole settled class. Since guesses only pair unfinished vertices, synthetic anchors let the refinement step still separate unfinished vertices by their adjacency to settled classes.

After the last round, the \emph{terminal step} settles all unfinished vertices and performs the removal step once more. Let \(E^X\) be the set of all edges removed from \(\hat X\). The \emph{candidate} is the lexicographically smallest permutation \(\pi\) of \([n]\) such that \(u\) and \(\pi(u)\) have the same color for every \(u\), and such that \(uv\in E^G\) if and only if \(\pi(u)\pi(v)\in E^H\) for all \(u, v\).

Once the samples are fixed, the colors, statuses, residual matrices, and the candidate depend only on the guesses \(\pi_0,\ldots ,\pi_{R-1}\), where each guess is chosen among the bijections that the colors and statuses produced by the earlier guesses permit. Such a sequence of guesses is a \emph{branch} if all multiplicity checks pass and the candidate exists, and its charge is the sum of the charges of its guesses. Let \(B=6c_Qt\), where \(c_Q\) is the constant of~\Cref{lem:charge}. The algorithm enumerates all branches of charge at most \(B\) in depth-first order and outputs the first enumerated candidate that is an isomorphism from \(G\) to \(H\), or reports \textsc{No} if there is none.

\subsection{Analysis}
\label{sec:upper-analysis}
We begin with the settling step. For a nonempty set \(S\) of vertices of \(X\) and a column \(j\), let \(a_j(S)=\min_{u\in S}a_j(u, S)\), which is the number of vertices of \(S\) that hold the less frequent value of column \(j\), or \(|S|\) if the column is constant on \(S\). The \emph{entropy} of \(S\) is \(e(S)=\sum_{u\in S}\sum_{j\in [n]}\log (|S|/a_j(u, S))\), which is \(|S|\) times the sum of the binary entropies of the columns of \(S\)~\cite{CoverT06}. The next lemma shows that the largest feasible subset is well defined, that few vertices of a class with low entropy remain unfinished, and that the rows in a feasible subset are close to each other.
\begin{lemma}
\label{lem:settling}
    Let \(C\) be an unfinished class of size \(c\) at the settling step of a main round.
    \begin{enumerate}
        \item If \(C\) has feasible subsets, then their union is feasible.
        \item After the settling step, \(O(e(C)/\tau_c)\) vertices of \(C\) are unfinished.
        \item If \(S\) is a feasible subset of \(C\) and \(u, v\in S\), then \(\sum_j\log(c/a_j(S))\le 2\tau_c\), where the sum is over the columns \(j\) with \(\hat X[u, j]\ne \hat X[v, j]\). In particular, the rows of \(u\) and \(v\) differ in at most \(2\tau_c\) columns.
    \end{enumerate}
\end{lemma}
\begin{proof}
    If \(u\in S\subseteq S'\), then \(a_j(u, S)\le a_j(u, S')\) for every column \(j\), and the summand of column \(j\) in a score is nonincreasing in this count. Hence \(f_C(u, S')\le f_C(u, S)\), so the union of two feasible subsets is feasible, which proves the first claim.

    For the second claim, start with \(S=C\) and delete vertices \(u\) with \(f_C(u, S)>\tau_c\) one at a time as long as \(|S|\ge 3c/4\). Throughout this process, every feasible subset is contained in \(S\). Indeed, if a deleted vertex \(u\) belonged to a feasible subset \(F\subseteq S\), then \(F\subseteq S\) would give \(f_C(u, F)\ge f_C(u, S)>\tau_c\), a contradiction. Hence the process ends either with the largest feasible subset or with \(|S|<3c/4\) and no feasible subset. Let \(e_S(u)=\sum_j\log(|S|/a_j(u, S))\), so that \(e(S)=\sum_{u\in S}e_S(u)\). By Gibbs' inequality~\cite{CoverT06}, evaluating the rows of \(S\setminus \{u\}\) with the column frequencies of \(S\) instead of their own can only increase the total, so \(e(S\setminus \{u\})\le e(S)-e_S(u)\). For a column with \(a_j(u, S)\le c/2\), we have \(z=\log(|S|/a_j(u, S))\ge \log (3/2)>\log(4/3)\), so \(\log(c/a_j(u, S))\le z+\log(4/3)<2z\). Hence \(e_S(u)\ge f_C(u, S)/2>\tau_c/2\) for every deleted vertex \(u\), and at most \(2e(C)/\tau_c\) vertices are deleted. If no feasible subset exists, then more than \(c/4\) vertices are deleted, so \(c<8e(C)/\tau_c\). In both cases, at most \(8e(C)/\tau_c\) vertices remain unfinished.

    For the third claim, in every column in which \(u\) and \(v\) differ, one of them, say \(u\), holds the less frequent value on \(S\), so \(a_j(u, S)=a_j(S)\le c/2\) and \(\log(c/a_j(S))\) is a summand of \(f_C(u, S)\). Hence the sum is at most \(f_C(u, S)+f_C(v, S)\le 2\tau_c\), and every summand is at least one.
\end{proof}

Next, we consider guessing according to an isomorphism. For an isomorphism \(\phi\) from \(G\) to \(H\), the \emph{true branch} is the sequence of guesses that agree with \(\phi\), that is, \(\pi_i\) maps every unfinished vertex \(g\in S_i^G\) with \(\phi(g)\in S_i^H\) to \(\phi(g)\) and is undefined elsewhere. The following lemma shows that the true branch produces an isomorphism as its candidate.

\begin{lemma}
\label{lem:true-branch}
    Let \(\phi\) be an isomorphism from \(G\) to \(H\). At every point of the true branch, \(u\) and \(\phi(u)\) have the same color and status, and \(\hat H[\phi(u),\phi(v)]=\hat G[u,v]\) for all \(u,v\in[n]\). Consequently, every multiplicity check on the true branch passes, the candidate exists, and the candidate is an isomorphism from \(G\) to \(H\), even if it differs from \(\phi\).
\end{lemma}
\begin{proof}
    We prove the first statement by induction over the steps. It holds initially. Suppose that it holds at the beginning of round \(i\). Then \(\pi_i\) preserves colors, and its charge is finite since \(\phi\) itself satisfies the event that defines \(\omega_C\). For an anchor \((g, \phi(g))\), we have \(\hat H[\phi(u), \phi(g)]=\hat G[u, g]\). For a synthetic anchor \((g, h)\), the vertex \(\phi^{-1}(h)\) has the same settled color as \(g\), and the block between an unfinished vertex \(u\) and this class is constant, so \(\hat H[\phi(u), h]=\hat G[u, g]\). The order of  the anchors depends only on vertices of \(G\) and on colors. Hence \(u\) and \(\phi(u)\) receive the same entries in the refinement step. In the settling step, \(a_{\phi(j)}(\phi(u), \phi(S))\) in \(\hat H\) equals \(a_j(u, S)\) in \(\hat G\). Hence \(\phi\) maps feasible subsets to feasible subsets, and since the largest feasible subset is unique by~\Cref{lem:settling}, \(\phi\) maps the largest feasible subset of every unfinished class \(C\) of \(G\) to that of \(\phi(C)\). In the removal step, \(\phi\) maps every part to a part and every block of \(\hat G\) to a block of \(\hat H\) with the same entries, so a block is replaced if and only if its image is replaced. Since the entry of \(u\) records which blocks between \(u\) and newly settled classes are replaced, \(u\) and \(\phi(u)\) receive the same entry. This completes the induction, and it shows that every multiplicity check passes and that \(uv\in E^G\) if and only if \(\phi(u)\phi(v)\in E^H\). Thus \(\phi\) satisfies both conditions on the candidate, so the candidate \(\pi\) exists.

    Every edge of \(G\) either belongs to \(E^G\) or remains in the final residual matrix, but not both, and the same holds for \(H\). In the final residual matrices, every block between two classes is constant, and by the first statement, the blocks between the classes of two given colors have the same value in both graphs. Since \(\pi\) preserves colors and removed edges, \(G[u, v]=H[\pi(u), \pi(v)]\) for all \(u, v\), so \(\pi\) is an isomorphism, as claimed.
\end{proof}

From now on, we fix an isomorphism \(\phi\) whenever \(G\cong H\), and we treat the state of the true branch, which is determined by the samples, as a random variable. The \emph{overlap} of round \(i\) is \(T_i=S_i^G\cap \phi^{-1}(S_i^H)\). Since \(S_i^G\) and \(\phi^{-1}(S_i^H)\) are independent uniformly random sets of size \(b_i\), \(|T_i|\) has a hypergeometric distribution with mean \(b_i^2/n\). Given \(|T_i|\), the set \(T_i\) is a uniformly random subset of \([n]\) of size \(|T_i|\), independent of the samples of the other rounds. By the Chernoff bound for the hypergeometric distribution~\cite{Hoeffding63}, \(\Pr[|T_i|<b_i^2/(2n)]\le e^{-b_i^2/(8n)}\). Let \(k=m^2/n\) be the mean of \(|T_i|\) in main rounds, and note that \(4\sqrt n\le k=O(\sqrt n)\). With this notation, we bound the charge of the true branch as follows.

\begin{lemma}
\label{lem:charge}
    There is an absolute constant \(c_Q\) such that the charge \(Q\) of the true branch satisfies \(\E[Q]\le c_Qt\). In particular, \(\Pr[Q>B]\le 1/6\).
\end{lemma}
We prove~\Cref{lem:charge} in three steps. We first bound the expected charge of a round in terms of the sizes of its unfinished classes. We then relate the entropy of the classes after a refinement step to the decrease of the \emph{potential}, which is the sum of \(|C|\log|C|\) over the unfinished classes \(C\) of \(G\). Finally, by~\Cref{lem:settling}, a class \(C\) keeps \(O(e(C)/\tau_c)\) unfinished vertices after a settling step, and since the potential starts at \(n\log n\) and never increases, summing over the rounds gives \(\E[Q]=O(t)\).

Let \(\eta(p)=-p\log p-(1-p)\log(1-p)\) be the binary entropy function, so that \(e(S)=|S|\sum_j\eta(a_j(S)/|S|)\). For a round \(i\), let \(q_i\) be the charge of the guess of round \(i\) on the true branch, so that \(Q=\sum_{i<R}q_i\). The following lemma bounds the expectation of \(q_i\).

\begin{lemma}
\label{lem:round-charge}
    Fix a round \(i\) and condition on the samples of the earlier rounds. Let \(W_i\) be the sum of \(|C|(\log |C|+2)\) over the unfinished classes \(C\) of \(G\) at the beginning of round \(i\). Then \(\E[\sum_C -\log \omega_C]\le (b_i/n)^2 W_i\), where the sum is over the same classes. In particular, \(\E[q_i]\le 1+(b_i/n)^2W_i\).
\end{lemma}
\begin{proof}
    Fix an unfinished class \(C\) of \(G\), let \(c = |C|\), and let \(C'=\phi(C)\),  which is the class of \(H\) with the same color by~\Cref{lem:true-branch}. If \(c=1\), the bijection between \(C\) and \(C'\) is unique, so \(\omega_C=1\) and \(-\log\omega_C=0\). We may therefore assume that \(c\ge2\). For a bijection \(\sigma:C\to C'\), let \(M_\sigma\) be the set of pairs \((g, \sigma(g))\) with \(g\in S_i^G\cap C\) and \(\sigma(g)\in S_i^H\). By definition, \(\omega_C=\Pr_{\sigma'}[M_{\sigma'}=M_\phi]\) for a uniformly random bijection \(\sigma'\), and this probability depends only on \(c, x=|S_i^G\cap C|,y=|S_i^H\cap C'|\), and \(|M_\phi|\). Let \(\sigma\) be a uniformly random bijection independent of the samples. Given \(S_i^G\) and \(y\), the set \(S_i^H\cap C'\) is a uniformly random subset of \(C'\) of size \(y\), so \(|M_\phi|\) and \(|M_\sigma|\) have the same conditional distribution. Hence \(\E[-\log \omega_C]\) equals the expectation of \(-\log \Pr_{\sigma '}[M_{\sigma'}=M_\sigma]\). For fixed samples, the average of this quantity over \(\sigma\) is the Shannon entropy of \(M_\sigma\). The set \(M_\sigma\) is determined by the \(xy\) indicators of the events \(\sigma(g)=h\) with \(g\in S_i^G\cap C\) and \(h\in S_i^H\cap C'\), each of probability \(1/c\), so its entropy is at most \(xy\cdot \eta(1/c)\) by subadditivity~\cite{CoverT06}. Since the samples are independent, \(\E[xy]=(b_ic/n)^2\). Finally, \(c\cdot \eta(1/c)=\log c+(c-1)\log\frac{c}{c-1}\le \log c+\log e<\log c+2\). The second claim follows from \(q_i\le 1+\sum_C(-\log \omega_C)\).
\end{proof}

The second step is the following lemma.

\begin{lemma}
\label{lem:entropy-drop}
    Fix a main round \(i\) and condition on the samples of the earlier rounds. Let \(\calS\) be a set of unfinished classes of \(G\) at the beginning of round \(i\), and let \(F=\sum_{C\in\calS}|C|\log |C|\). Let \(F'\) and \(e'\) be the sums of \(|C'|\log|C'|\) and of \(e(C')\), respectively, over the classes \(C'\) after the refinement step of round \(i\) that are contained in members of \(\calS\). Then \(\E[e']\le (2n/k)\E[F-F']+n^2e^{-k/8}\).
\end{lemma}
\begin{proof}
    Let \(u\) be an unfinished vertex and \(j\in T_i\). If \(j\) is unfinished, then \((j, \phi(j))\) is an anchor. Otherwise, the settled class of \(j\) occurs in both samples, and its synthetic anchor \((g, h)\) satisfies \(\hat G[u, g]=\hat G[u, j]\), since the block between \(u\) and this class is constant. In both cases, two vertices of a class that differ in column \(j\) receive different colors. Hence the classes after the refinement step refine the partition obtained from \(\calS\) by splitting according to the columns in \(T_i\).

    For a family \(\calP\) of disjoint vertex sets and a column \(j\), let \(\ent_j(\calP)=\sum_{P\in\calP}|P|\eta(a_j(P)/|P|)\). Splitting every member of \(\calP\) according to column \(j\) decreases \(\sum_{P\in\calP}|P|\log |P|\) by exactly \(\ent_j(\calP)\), and by the concavity of \(\eta\), refining \(\calP\) does not increase \(\ent_j(\calP)\). Moreover, \(e'=\sum_j\ent_j(\calP')\), where \(\calP'\) is the family of classes after the refinement step that are contained in members of \(\calS\).

    Condition on \(|T_i|=\nu\), and let \(j_1,\ldots, j_\nu\) be the elements of \(T_i\) in a uniformly random order. Given \(j_1,\ldots,j_s\), the column \(j_{s+1}\) is uniformly distributed over the other \(n-s\) columns. Let \(\calP_s\) be obtained from \(\calS\) by splitting according to \(j_1,\ldots,j_s\). Since \(\ent_j(\calP_s)=0\) for the columns already used and \(\calP'\) refines \(\calP_s\), the expected decrease of the potential in the next split is
    \[
    \frac{1}{n-s}\sum_{j\in[n]}\ent_j(\calP_s)\ge \frac{1}{n}\sum_{j\in [n]}\ent_j(\calP')=\frac{e'}{n}.
    \]
    Further splitting only decreases the potential, so \(\E[F-F'\mid |T_i|=\nu]\ge (\nu/n)\E[e'\mid |T_i|=\nu]\). Since \(e'\le n^2\) and \(\Pr[|T_i|<k/2]\le e^{-k/8}\), splitting the expectation of \(e'\) according to whether \(|T_i|\ge k/2\) proves the lemma.
\end{proof}

We now prove the bound on the total charge.
\begin{proof}[Proof of~\Cref{lem:charge}]
    By~\Cref{lem:round-charge}, \(\E[Q]\le R+\sum_i(b_i/n)^2\,\E[W_i]\), and \(W_i\le n(\log n+2)\) holds automatically. The sample sizes of the warm-up rounds double from round to round and stay below \(m\), so their squares sum to less than \(4m^2/3\). Hence the warm-up rounds and the first main round contribute at most \(R+7k(\log n+2)/3=O(t)\).

    Let \(i\) be a main round other than the last one, and let \(e_i\) be the sum of \(e(C)\) over the unfinished classes \(C\) after the refinement step of round \(i\). We first consider the vertices that remain unfinished from large classes \(C\) of size \(c\) at round \(i\). By the proof of~\Cref{lem:settling}, there are at most \(8e(C)/\tau_c\) of them, and each contributes at most \(\log c+2\) to \(W_{i+1}\). Since \(\tau_c\ge\sqrt n(1+\log c)\), they contribute at most \(16e(C)/\sqrt n\). We apply~\Cref{lem:entropy-drop} to all unfinished classes. The potential is at most \(n\log n\) initially and never increases, so \(\sum_i\E[e_i]\le 2n^2\log n/k+2\lceil\log n\rceil n^2e^{-k/8}\le 3n^2\log n/k\). The factor of a main round in~\Cref{lem:round-charge} is \((m/n)^2=k/n\), so these vertices contribute at most \((k/n)\cdot 16/\sqrt n\cdot 3n^2\log n/k=O(\sqrt n\log n)=O(t)\) to \(\E[Q]\).

    Every other unfinished vertex at the beginning of round \(i+1\) belongs to a small class, which has at most \(\lceil\log n\rceil^8\) vertices, so it contributes \(O(\log\log n)\) to \(W_{i+1}\). We say that a vertex makes its \emph{first appearance} at the beginning of a main round \(i\) if it belongs to a small unfinished class at this time, and \(i\) is the first main round or the vertex belongs to a large class at the beginning of round \(i-1\). Since classes only split, each vertex makes at most one first appearance. Let \(\calS_i\) be the set of small unfinished classes at the beginning of round \(i\), and define \(F_i\), \(F_i'\), and \(e_i'\) for \(\calS_i\) as in~\Cref{lem:entropy-drop}. A vertex of a small class at the beginning of round \(i+1\) that does not make its first appearance there has remained unfinished from a class counted in \(e_i'\). Since \(\tau_c\ge\sqrt n\) for small classes, there are at most \(8e_i'/\sqrt n\) such vertices. The function \(z\mapsto z\log z\) is superadditive, and a vertex making its first appearance adds \(O(\log\log n)\) to the potential of the small classes. Hence \(F_{i+1}-F_i'\) is at most \(O(\log\log n)\) times the number of first appearances at round \(i+1\). Summing over the main rounds gives \(\sum_i(F_i-F_i')=O(n\log\log n)\), and~\Cref{lem:entropy-drop} gives \(\sum_i\E[e_i']=O(n^2\log\log n/k)\). Hence, counting first appearances separately, the expected number of pairs of a main round and an unfinished vertex of a small class at the beginning of this round is at most \(n+O(n^{3/2}\log\log n/k)=O(n\log\log n)\). Each such pair contributes \(O(\log\log n)\) to the corresponding \(W_i\), so with the factor \(k/n\) of a main round, the small classes contribute \(O(k(\log\log n)^2)=O(\sqrt n(\log\log n)^2)=o(t)\) to \(\E[Q]\). Altogether, \(\E[Q]\le c_Qt\) for an absolute constant \(c_Q\), and Markov's inequality gives \(\Pr[Q>6c_Qt]\le 1/6\).
\end{proof}

It remains to bound the number of enumerated branches.

\begin{lemma}
\label{lem:branch-count}
    For every choice of the samples and every \(i\le R\), at most \(2^B\) sequences of guesses for rounds \(0,\ldots,i-1\) have total charge at most \(B\).
\end{lemma}

\begin{proof}
    Assign to a sequence of guesses the \emph{mass} \(\prod\omega_C\), where the product is over its rounds and the unfinished classes \(C\) of these rounds. For a fixed state, a guess consists of one partial bijection from \(S_i^G\cap C\) to \(S_i^H\cap C'\) for every unfinished class \(C\) of \(G\), and for each \(C\), the events defining \(\omega_C\) for different partial bijections are disjoint. Hence the masses of all extensions of a sequence by one guess sum to at most its own mass, and by induction, the masses of all sequences of the same length sum to at most one. Since a sequence of charge at most \(B\) has mass at least \(2^{-B}\), at most \(2^B\) sequences of the same length have charge at most \(B\), which completes the proof.
\end{proof}

By Lemmas~\ref{lem:true-branch}, \ref{lem:charge}, and~\ref{lem:branch-count}, the algorithm of~\Cref{sec:upper-algorithm} always reports \textsc{No} if \(G\not\cong H\), outputs an isomorphism with probability at least \(5/6\) if \(G\cong H\), and enumerates at most \(2^B\) branches. We conclude the analysis with a property of the true branch that is needed in~\Cref{sec:upper-streaming}. The \emph{distance} between two vertices \(u\) and \(v\) of \(X\) is the number of columns \(j\) with \(\hat X[u,j]\neq\hat X[v,j]\), and the \emph{diameter} of a class is the largest distance between two of its vertices. The distance between two unfinished vertices with the same color never increases, since their colors record which blocks between them and newly settled classes were replaced. For a round \(i\), let \(\kappa_i=8n^2\lceil\log n\rceil/b_i^2\). As in Babai's analysis of strongly regular graphs~\cite{Babai80}, if two vertices differ in \(\kappa_i\) columns, then the overlap of round \(i\) misses all of these columns only with probability \(O(n^{-5})\). This leads to the following lemma.

\begin{lemma}
\label{lem:diameter}
    With probability \(1-o(1)\), the following holds on the true branch.
    \begin{enumerate}
        \item After the refinement step of every round \(i\), every unfinished class has diameter less than \(\kappa_i\). In particular, this diameter is less than \(2t\) if \(i\) is a main round.
        \item After the last round, every unfinished class has diameter at most \(\sqrt n\).
    \end{enumerate}
\end{lemma}

\begin{proof}
    Since \(b_i\ge t\), we have \(\Pr[|T_i|<b_i^2/(2n)]\le e^{-\log^2n/8}\) for every round \(i\), so with probability \(1-o(1)\), all rounds satisfy \(|T_i|\ge b_i^2/(2n)\).

    For the first claim, fix a round \(i\), condition on the samples of the earlier rounds, and consider two unfinished vertices of \(G\) with the same color at the beginning of round \(i\) and at distance at least \(\kappa_i\). As shown in the proof of~\Cref{lem:entropy-drop}, they receive different colors if \(T_i\) contains a column in which they differ. Given \(|T_i|=\nu\) with \(\nu\ge b_i^2/(2n)\), the set \(T_i\) misses all these columns with probability at most \((1-\kappa_i/n)^\nu\le e^{-4\lceil\log n\rceil}\le n^{-5}\). Hence the probability that \(|T_i|\ge b_i^2/(2n)\) and the two vertices keep a common color is at most \(n^{-5}\), and the same holds for \(H\). A union bound over \(2n^2\) pairs and \(R\) rounds proves the first claim, since distances do not increase. In a main round, \(\kappa_i=8n\lceil\log n\rceil/k\le 2\sqrt n\lceil\log n\rceil\le 2t\).

    For the second claim, call two vertices \emph{bad} if they are unfinished, have the same color, and are at distance more than \(\sqrt n\). Since distances do not increase and classes only split, two vertices that are bad after the last round are bad at the beginning of every main round. Fix a main round \(i\) and condition on the samples of the earlier rounds. If two vertices are bad at the beginning of round \(i\), then the probability that \(|T_i|\ge k/2\) and they remain bad after the refinement step is at most \(e^{-(k/2)\sqrt n/n}\le e^{-2}\). By the chain rule over the \(2\lceil\log n\rceil\) main rounds, the probability that two fixed vertices are bad after the last round and \(|T_i|\ge k/2\) holds in every main round is at most \(e^{-4\lceil\log n\rceil}\le n^{-5}\). A union bound over \(2n^2\) pairs completes the proof.
\end{proof}

\subsection{Streaming Implementation}
\label{sec:upper-streaming}
We now carry out the algorithm in one pass. All random choices are made before the pass, and during the pass, the algorithm maintains the linear sketches listed in~\Cref{tab:sketches}. After the pass, it enumerates the sequences of guesses and simulates every step using only these sketches. For \(X\in\{G,H\}\), let \(\hat X_i\) be the residual matrix of \(X\) at the beginning of round \(i\) on the current sequence of guesses, which is also the residual matrix during round \(i\) before its removal step.

\paragraph{Recovering rows from fingerprints.}
The refinement, settling, and removal steps only use the columns that are not constant on a class, and these columns are determined by the differences between the rows of the class. Let \(C\) be a class of \(X\) with smallest vertex \(u_0\), and let \(w_u=\hat X_i[u,\cdot]-\hat X_i[u_0,\cdot]\in\{-1,0,1\}^n\) for \(u\in C\). A column \(j\) is constant on \(C\) if and only if \(w_u[j]=0\) for every \(u\in C\). Otherwise, column \(j\) takes both values on \(C\), so \(\min_{v\in C}\hat X_i[v,j]=0\), and hence \(\hat X_i[u,j]=w_u[j]-\min_{v\in C}w_v[j]\) for every \(u\in C\). Thus the vectors \(w_u\) determine every column that is not constant on \(C\), and we refer to this as \emph{normalization}. The nonzero entries of each column of these vectors have the same sign, which is positive if \(\hat X_i[u_0,j]=0\) and negative otherwise. The simulation uses this below to detect wrong decodings.

To recover such differences, we use Karp--Rabin-style polynomial fingerprints~\cite{KarpR87}. For a finite field \(\F\), a point \(z\in\F\), a set \(U\subseteq[n]\), and an integer vector \(w\) indexed by a superset of \(U\), let \(\fp_U(w)=\sum_{j\in U}w[j]\,z^{j-1}\). Each kind of fingerprint below has its own field and its own uniformly random point, so we omit them from the notation. These points are independent of each other and of all other random choices. Fingerprints are linear in \(w\), so the fingerprint of a difference of two rows is the difference of their fingerprints. The following standard lemma recovers a vector from its fingerprint if the vector belongs to a list that is fixed in advance.

\begin{lemma}
\label{lem:decoding}
    Let \(p\ge 3\) be a prime, and let \(z\) be uniformly random in \(\F_p\). Consider finitely many \emph{requests}, each consisting of a set \(U\subseteq[n]\), a vector \(w^*\in\{-1,0,1\}^U\), and a list \(\mathcal L\subseteq\{-1,0,1\}^U\), all fixed independently of \(z\). Given \(\fp_U(w^*)\), the \emph{decoder} returns the unique \(w\in\calL\) with \(\fp_U(w)=\fp_U(w^*)\) and \emph{fails} if no such unique vector exists. With probability at least \(1-(n-1)N/p\), where \(N\) is the total length of the lists, the decoder returns \(w^*\) for every request with \(w^*\in\calL\) and fails for every other request.
\end{lemma}

\begin{proof}
    For \(w\in\calL\setminus\{w^*\}\), the difference \(\fp_U(w)-\fp_U(w^*)\) is a polynomial in \(z\) of degree less than \(n\) with coefficients in \(\{-2,\ldots,2\}\), not all zero. Since \(p\ge 3\), it is a nonzero polynomial over \(\F_p\) and has at most \(n-1\) roots. A union bound over all lists completes the proof.
\end{proof}

For \(U\subseteq[n]\) and \(\lambda\ge 0\), let \(\calL(U,\lambda)\) be the set of vectors in \(\{-1,0,1\}^U\) with at most \(\lambda\) nonzero entries. Note that \(|\calL(U,\lambda)|\le(\lambda+1)(2e|U|/\lambda)^\lambda\) for \(1\le\lambda\le|U|\).

\paragraph{Simulating the algorithm.}
\Cref{tab:sketches} lists the sketches, where \(\lambda_i\), \(c_L\), and the census are defined below. Each sketch is a linear function of the adjacency matrices over \(\F_p\), where \(p\) is the smallest prime that is at least its stated field size. For every update, the algorithm adds the contribution of the edge to every sketch, with a negative sign for a deletion. Hence, at the end of a graph stream, the stored values are the sketches of \(G\) and \(H\). By linearity, the fingerprint of a residual row \(\hat X_i[u,\cdot]\) equals the fingerprint of \(X[u,\cdot]\) minus the contributions of the edges at \(u\) that were removed before round \(i\). Storing the removed edges could take too much space, so the simulation does not store them. Since we do not bound the running time, it instead recomputes the removal step of a round whenever it needs to know whether an edge was removed in that round. The removal step of a round only uses earlier rounds, so the recursion has depth at most \(R+1\).

\begin{table}[t]
\centering
\caption{The sketches kept for each graph \(X\in\{G,H\}\) and each vertex \(u\).}
\label{tab:sketches}
    \begin{tabular}{lll}
        \hline
        Sketch & Field size & Bits per vertex\\
        \hline
        \(X[u,j]\) for \(j\in S_0^X\) & \(2\) & \(t\)\\
        \(\operatorname{fp}_{S_i^X}(X[u,\cdot])\) for \(1\le i<R\) & \(n^{10}|\mathcal L(S_i^X,\lambda_i)|\) & \(O(t)\) in total\\
        \(\operatorname{fp}_{[n]}(X[u,\cdot])\) & \(n^{10}2^{c_Lt}\) & \(O(t)\)\\
        \((G\mathbf x)[u]\) or \((H\mathbf y)[u]\) & \(8n^22^B\) & \(O(t)\)\\
        census & \(n^{10}\) & \(o(t)\) on average\\
        \hline
    \end{tabular}
\end{table}

Decoding failures are handled according to the purpose of the decoding. A failed decoding or a column with entries of both signs while the settling step tests a set \(S\) rejects \(S\), and a failed decoding within the census is handled as described below. Any other failed decoding, and any other inconsistency in the decoded data, makes the simulation discard the current sequence of guesses. Here an inconsistency is a column of decoded differences with entries of both signs, or an entry of a block in the removal step that is recovered with two different values. On the true branch, this does not happen if the lists contain the decoded differences and all decodings are correct. These rules make the simulation well defined on every sequence of guesses, also when it recomputes earlier rounds.

In the refinement step of round \(0\), the appended entries are read off from the stored bits \(X[u,j]\) with \(j\in S_0^X\), since \(\hat X_0=X\). In a round \(i\ge 1\), the simulation decodes \(\hat X_i[u,S_i^X]-\hat X_i[u_0,S_i^X]\) for every unfinished class \(C\) and \(u\in C\) from the restricted fingerprints with the list \(\calL(S_i^X,\lambda_i)\), where \(\lambda_i=\min\{b_i,\lceil 2\kappa_{i-1}b_i/n\rceil+8\lceil\log n\rceil\}\). On the true branch, two vertices of \(C\) differ in fewer than \(\kappa_{i-1}\) columns by~\Cref{lem:diameter}, so they differ in fewer than \(\kappa_{i-1}b_i/n\) columns of \(S_i^X\) in expectation, and \(\lambda_i\) adds a margin for concentration. Since the warm-up rounds double the sample sizes from \(t\), we have \(\sum_i\lambda_i=O(\sqrt n)\) by~\Cref{lem:space}. Normalization restricted to \(S_i^X\) then gives all entries of the refinement step, because the anchors of round \(i\) lie in the samples.

In the settling step, consider an unfinished class \(C\) of size \(c\). For every \(S\subseteq C\) with \(|S|\ge 3c/4\), the simulation decodes the differences between the vertices of \(S\) and its smallest vertex from the row fingerprints with a list \(\calL_C\). Unless \(S\) is rejected by the rules above, it obtains every column that is not constant on \(S\) by normalization. A column that is constant on \(S\) satisfies \(a_j(u,S)=|S|>c/2\) and does not contribute to any score, so the simulation can compute all scores. Among the sets that are not rejected and whose scores are at most \(\tau_c\), it settles one of maximum size, breaking ties lexicographically, and it settles no vertex of \(C\) if there is no such set. If every decoding returns the correct difference or fails, and if \(\calL_C\) contains all differences within feasible subsets, then exactly the feasible subsets pass. In addition, \(\calL_C\) must have \(2^{O(t)}\) vectors, so that the row fingerprints take \(O(t)\) bits. For a small class, the list \(\calL_C=\calL([n],2\lceil\sqrt n\,\rceil)\) contains all differences within feasible subsets by~\Cref{lem:settling} and has \(2^{O(t)}\) vectors by the bound on \(|\calL(U,\lambda)|\). For a large class,~\Cref{lem:settling} bounds a weighted number of differing columns, where column \(j\) has weight \(\log(c/a_j(S))\). Since every weight is at least one, two vertices of a feasible subset differ in at most \(2\tau_c\) columns. However, if \(c=n^{\Omega(1)}\), the list \(\calL([n],2\tau_c)\) has \(2^{\Theta(t\log n)}\) vectors. We therefore let \(\calL_C\) be the list of vectors whose nonzero entries have small total estimated weight. The weights are estimated from the census, which detects single differing columns through sparse random masks and fingerprints. This construction is inspired by the subsampling and sparse-recovery ideas used in dynamic sampling and \(\ell_0\)-sampling~\cite{JowhariST11}.

\paragraph{The census.}
We now describe the census and the lists \(\calL_C\) of large classes. Let \(C\) be a large class of \(X\) of size \(c\) after the refinement step of a main round \(i\). For a column \(j\), let \(p_j\) be the fraction of vertices of \(C\) that hold the less frequent value of column \(j\) of \(\hat X_i\), where \(p_j=0\) if the column is constant on \(C\).

Let \(d_{\min}\) be the largest power of two that is at most \(\lceil\log n\rceil^8\). For every power of two \(d\) with \(d_{\min}\le d\le n\) and for both graphs, the census contains \(N_d=16t\lceil\sqrt d\,\rceil\lceil\log n\rceil\) \emph{probes} of \emph{scale} \(d\). A probe consists of two independent uniformly random sequences of \(\lceil n/d\rceil\) distinct vertices and a random \emph{mask} \(\Gamma\subseteq[n]\). To define the mask, let \(q\) be the smallest prime with \(q\ge n\), draw \(\alpha_0\) and \(\alpha_1\) uniformly from \(\F_q\), and put \(j\in\Gamma\) if \(\alpha_1j+\alpha_0\), viewed as an integer in \(\{0,\ldots,q-1\}\), is less than \(\lfloor q/(32t)\rfloor\). This hash function is pairwise independent~\cite{WegmanC81}, so every column belongs to \(\Gamma\) with probability \(\rho=\lfloor q/(32t)\rfloor/q\in(1/(64t),1/(32t)]\), and these events are pairwise independent. For every vertex \(u\) in the two sequences, the census stores \(\fp_\Gamma(X[u,\cdot])\), with a point common to all probes.

To estimate \(p_j\), let \(d\) be the power of two with \(d\le c<2d\). For each probe of scale \(d\) for \(X\), let \(u\) and \(v\) be the first vertices of \(C\) in its two sequences, and skip the probe if one of the sequences contains no vertex of \(C\). Otherwise, the simulation decodes the restriction of \(\hat X_i[u,\cdot]-\hat X_i[v,\cdot]\) to \(\Gamma\) from the residual masked fingerprints, with the list \(\{\pm\vece_j: j\in\Gamma\}\), where \(\vece_j\) is the unit vector of column \(j\). If the decoder returns \(\pm\vece_j\), it increments a counter \(Y_j\), and if the decoding fails, the probe changes no counter. Let \(\beta\) be the probability that a uniformly random sequence of \(\lceil n/d\rceil\) distinct vertices contains a vertex of \(C\), and let \(\gamma=N_d\rho\beta^2\). The estimate \(\hat p_j\) is \(0\) if \(Y_j<64\lceil\log n\rceil\), and otherwise it is \(\min\{1/2,Y_j/(8\gamma)\}\) rounded down to a multiple of \(2^{-4\lceil\log n\rceil}\). Finally, let \(\tilde p_j=\max\{\hat p_j,1/n\}\) and
\[
\calL_C=\Bigl\{w\in\{-1,0,1\}^n\colon\prod_{j\colon w[j]\neq 0}\tilde p_j\ge 2^{-18t}\Bigr\}.
\]
Thus \(\log(1/\tilde p_j)\) is the estimated weight of column \(j\), and \(\calL_C\) consists of the vectors whose nonzero entries have total estimated weight at most \(18t\).

Next, we show how the simulation finds the removed edges. In the removal step, the simulation knows every column that is not constant on a newly settled class \(P\), together with its entries. Consider a binary matrix whose nonconstant rows and columns are known, together with their entries. An entry in a constant row equals the entry of this row in any nonconstant column, and the same holds with rows and columns exchanged. Hence the matrix is determined if it has a nonconstant row or column, and it is constant otherwise. Now let \(\hat X_i[P,P']\) be a block with \(P\) newly settled. Its nonconstant columns are among the columns that are not constant on \(P\), so the simulation knows them. By symmetry, its nonconstant rows correspond to the columns of \(P\) that are not constant on \(P'\). They are known if \(P'\) is newly settled, and there are none if \(P'\) is an older settled class or a single vertex. Hence the simulation determines the removed edges of every block that involves a newly settled class, and all other blocks are constant. In the terminal step, every unfinished class becomes newly settled, and the simulation decodes the differences within it with the list \(\calL([n],\sqrt n)\). Finally, it finds the candidate by enumerating permutations. The next lemma shows that, on the true branch, the lists are short and contain the differences that the simulation needs.

\begin{lemma}
\label{lem:lists}
    There is an absolute constant \(c_L\) such that, with probability \(1-o(1)\), the following holds on the true branch.
    \begin{enumerate}
        \item In every refinement step, every decoded difference belongs to its list.
        \item In every settling step and every class \(C\), the list \(\calL_C\) has at most \(2^{c_Lt}\) vectors and contains the difference of any two vertices of a common feasible subset of \(C\).
        \item In the terminal step, every decoded difference belongs to \(\calL([n],\sqrt n)\), which has at most \(2^{c_Lt}\) vectors.
    \end{enumerate}
\end{lemma}

To prove~\Cref{lem:lists}, we first show that the estimates of the census are accurate on the true branch.

\begin{lemma}
\label{lem:census}
    Condition on samples for which the conclusion of~\Cref{lem:diameter} holds. With probability \(1-o(1)\) over the census, for every large class \(C\) after the refinement step of a main round on the true branch, in either graph, and for every column \(j\), we have \(0\le\hat p_j\le p_j/2\), and \(\hat p_j\ge p_j/64\) if \(p_j\ge d^{-1/4}\).
\end{lemma}

\begin{proof}
    Fix samples for which the conclusion of~\Cref{lem:diameter} holds. They determine the classes of the true branch, and the census is independent of them. We say that a probe of scale \(d\) that is not skipped \emph{isolates} column \(j\) if the restriction of \(\hat X_i[u,\cdot]-\hat X_i[v,\cdot]\) to its mask equals \(\pm\vece_j\), and we let \(Y_j^*\) be the number of probes that isolate column \(j\). If every decoding of the census is correct, then \(Y_j=Y_j^*\). We first show that the estimates computed from \(Y_j^*\) instead of \(Y_j\) satisfy the lemma, and we then bound the probability of a decoding error.

    A sequence meets \(C\) with probability \(\beta\ge 1-(1-c/n)^{\lceil n/d\rceil}\ge 1-1/e>1/2\), and the first vertex of \(C\) in it is uniformly distributed over \(C\). Hence a probe that is not skipped selects two independent uniformly random vertices \(u,v\in C\), which differ in column \(j\) with probability \(2p_j(1-p_j)\in[p_j,2p_j]\). In this case, since the diameter of \(C\) is less than \(2t\) by~\Cref{lem:diameter} and by pairwise independence, the probe isolates column \(j\) with probability between \((1-2t\rho)\rho\ge 15\rho/16\) and \(\rho\). The probes are independent, so \(Y_j^*\) has a binomial distribution whose mean \(\mu_j\) satisfies \(\frac{15}{16}\gamma p_j\le\mu_j\le 2\gamma p_j\).

    For the upper bound, Chernoff bounds show that the probability that \(Y_j^*\ge 64\lceil\log n\rceil\) and \(Y_j^*>2\mu_j\) is at most \(e^{-(32/3)\lceil\log n\rceil}\). Indeed, if \(\mu_j\ge 32\lceil\log n\rceil\), this follows from the upper tail bound, and otherwise \(Y_j^*\) is dominated by a binomial variable with mean \(32\lceil\log n\rceil\). On the complementary event, the estimate is either \(0\) or at most \(Y_j^*/(8\gamma)\le\mu_j/(4\gamma)\le p_j/2\).

    For the lower bound, suppose that \(p_j\ge d^{-1/4}\). Since \(\gamma\ge N_d\rho/4>\sqrt d\lceil\log n\rceil/16\) and \(d\ge d_{\min}>\log^8n/2\), we have \(\mu_j>\frac{15}{256}d^{1/4}\lceil\log n\rceil\ge 128\lceil\log n\rceil\) for sufficiently large \(n\). By the lower tail bound, \(\Pr[Y_j^*<3\mu_j/4]\le e^{-\mu_j/32}\le e^{-4\lceil\log n\rceil}\). On the complementary event, \(Y_j^*\ge 96\lceil\log n\rceil\) and \(\min\{1/2,Y_j^*/(8\gamma)\}\ge\frac{45}{512}p_j\ge p_j/16\). Rounding down loses at most \(n^{-4}\le p_j/32\), since \(p_j\ge n^{-1/4}\), so the estimate is at least \(p_j/32\).

    A union bound over at most \(4\lceil\log n\rceil n^2\) choices of a main round, a graph, a class, and a column shows that, with probability \(1-o(1)\), the estimates computed from the counts \(Y_j^*\) satisfy the lemma. Finally, the decoding requests of the census on the true branch are fixed independently of its point. There are at most \(n^3\) requests, each with a list of at most \(2n\) vectors, so by~\Cref{lem:decoding} and the field size in~\Cref{tab:sketches}, every decoding is correct with probability at least \(1-2n^{-5}\). In this case, \(Y_j=Y_j^*\) for all classes and columns, which completes the proof.
\end{proof}

With accurate estimates, the lists \(\calL_C\) are short and contain the differences that the settling step needs.

\begin{lemma}
\label{lem:wlist}
    Suppose that the conclusions of Lemmas~\ref{lem:diameter} and~\ref{lem:census} hold, and let \(C\) be a large class after the refinement step of a main round \(i\) on the true branch. Then \(|\calL_C|\le 2^{22t}\), and \(\calL_C\) contains \(\hat X_i[u,\cdot]-\hat X_i[v,\cdot]\) for every feasible subset \(S\) of \(C\) and all \(u,v\in S\).
\end{lemma}

\begin{proof}
    Every \(w\in\calL_C\) satisfies \(\prod_{j\colon w[j]\neq0}\tilde p_j\ge 2^{-18t}\), and the sum of these products over all \(w\in\{-1,0,1\}^n\) is \(\prod_j(1+2\tilde p_j)\). Hence \(|\calL_C|\le 2^{18t}\prod_j(1+2\tilde p_j)\). Since \(\hat p_j\le p_j/2\), we have \(1+2\tilde p_j\le(1+p_j)(1+2/n)\), and \(\log(1+p_j)\le p_j\log e\le 3p_j(1-p_j)\) because \(p_j\le 1/2\). The sum \(\sum_j2p_j(1-p_j)\) is the expected distance between two independent uniformly random vertices of \(C\), which is less than \(2t\). Therefore \(\sum_j\log(1+2\tilde p_j)<3t+3\), and \(|\calL_C|\le 2^{21t+3}\le 2^{22t}\).

    For the second claim, note that \(8\log\log n<\log c\le\log n\), and let \(w=\hat X_i[u,\cdot]-\hat X_i[v,\cdot]\). Consider a column \(j\) with \(w[j]\neq 0\), and let \(I_j=\log(c/a_j(S))\). The less frequent value of column \(j\) in \(C\) occurs at \(p_jc\) vertices of \(C\), so \(a_j(S)\le p_jc\) and \(I_j\ge\log(1/p_j)\ge 1\). If \(p_j\ge d^{-1/4}\), then \(\tilde p_j\ge p_j/64\), so \(\log(1/\tilde p_j)\le I_j+6\le 7I_j\). If \(p_j<d^{-1/4}\), then \(\log(1/\tilde p_j)\le\log n\), whereas \(I_j\ge\log(1/p_j)>(\log d)/4>(\log c-1)/4\ge(\log c)/8\), since \(d>c/2\). In both cases, \(\log(1/\tilde p_j)\le(8\log n/\log c)I_j\). By~\Cref{lem:settling} and since \(\tau_c=\lceil\sqrt n\,\rceil(1+\log c)\), we obtain
    \[
    \sum_{j\colon w[j]\neq 0}\log\frac{1}{\tilde p_j}\le\frac{8\log n}{\log c}\cdot 2\lceil\sqrt n\,\rceil(1+\log c)=16\lceil\sqrt n\,\rceil\log n\Bigl(1+\frac{1}{\log c}\Bigr)<18t,
    \]
    so \(w\in\calL_C\).
\end{proof}

We can now prove~\Cref{lem:lists} with \(c_L=22\).

\begin{proof}[Proof of~\Cref{lem:lists}]
    For the first claim, it suffices to show that, with probability \(1-o(1)\), for every round \(1\le i<R\), every graph \(X\), every unfinished class of \(X\) at the beginning of round \(i\), and any two vertices \(u,u'\) of this class, the vector \(\hat X_i[u,S_i^X]-\hat X_i[u',S_i^X]\) has at most \(\lambda_i\) nonzero entries. Fix a round \(i\ge 1\), a graph \(X\), and two vertices \(u\) and \(u'\). Let \(\calA\) be the event that, at the beginning of round \(i\), the vertices \(u\) and \(u'\) belong to a common unfinished class and differ in fewer than \(\kappa_{i-1}\) columns. This event depends only on the samples of the earlier rounds, and \(S_i^X\) is independent of them. Condition on samples of the earlier rounds for which \(\calA\) holds. Then the number \(Z\) of nonzero entries of \(\hat X_i[u,S_i^X]-\hat X_i[u',S_i^X]\) is the number of the differing columns in a uniformly random set of size \(b_i\), so \(Z\) has a hypergeometric distribution with mean \(\mu<\kappa_{i-1}b_i/n\). By Hoeffding's comparison with sampling with replacement~\cite{Hoeffding63}, \(\E[e^Z]\le e^{(e-1)\mu}\), so Markov's inequality gives \(\Pr[Z>2\mu+8\lceil\log n\rceil]\le e^{(e-3)\mu-8\lceil\log n\rceil}\le n^{-8}\). Since \(Z\le b_i\), we obtain \(\Pr[Z>\lambda_i]\le n^{-8}\). Hence the probability that \(\calA\) holds and \(Z>\lambda_i\) is at most \(n^{-8}\). By a union bound over at most \(R\) rounds, two graphs, and \(n^2\) pairs of vertices, with probability \(1-o(1)\), we have \(Z\le\lambda_i\) whenever \(\calA\) holds. Finally, by~\Cref{lem:diameter} and since distances do not increase and classes only split, with probability \(1-o(1)\), the event \(\calA\) holds whenever \(u\) and \(u'\) belong to a common unfinished class at the beginning of round \(i\).

    For a small class, the second claim always holds. Indeed, by~\Cref{lem:settling}, two vertices of a feasible subset differ in at most \(2\tau_c=2\lceil\sqrt n\,\rceil\) columns, and \(|\calL([n],2\lceil\sqrt n\,\rceil)|\le(2\lceil\sqrt n\,\rceil+1)(e\sqrt n)^{2\lceil\sqrt n\,\rceil}\le 2^{2t}\) for sufficiently large \(n\). For a large class, the second claim follows from Lemmas~\ref{lem:diameter}, \ref{lem:census}, and~\ref{lem:wlist}. The third claim follows from~\Cref{lem:diameter} and \(|\calL([n],\sqrt n)|\le|\calL([n],2\lceil\sqrt n\,\rceil)|\).
\end{proof}

\paragraph{Verification.}
The simulation cannot check directly whether a candidate is an isomorphism. Instead, it uses a variant of Freivalds' technique for verifying matrix products~\cite{Freivalds77}, in which the random vectors are replaced by powers of a single random field element, so that the error is small enough for a union bound over the at most \(2^B\) candidates. Let \(z_V\) be uniformly random in \(\F_p\), where \(p\) is the smallest prime with \(p\ge 8n^2 2^B\), independently of all other random choices, and let \(\vecx[j]=z_V^{j-1}\) and \(\vecy[j]=z_V^{n(j-1)}\) for \(j\in[n]\). The algorithm keeps the vectors \(G\vecx\) and \(H\vecy\). The \emph{test value} of a permutation \(\pi\) of \([n]\) is
\[
\sum_{j\in[n]}(H\vecy)[\pi(j)]\,\vecx[j]-\sum_{j\in[n]}\vecy[\pi(j)]\,(G\vecx)[j].
\]
The algorithm returns the first enumerated candidate whose test value
is zero, or reports \textsc{No} if no candidate passes. The following
lemma justifies this test.

\begin{lemma}
\label{lem:verify}
    The test value of every isomorphism from \(G\) to \(H\) is zero. For every set of at most \(2^B\) permutations that is fixed independently of \(z_V\), the probability that the set contains a permutation that is not an isomorphism but has test value zero is at most \(1/8\).
\end{lemma}

\begin{proof}
    Let \(P_\pi\) be the permutation matrix with \(P_\pi[\pi(j),j]=1\). Since \(H\) is symmetric, the test value equals \(\vecy^\top(HP_\pi-P_\pi G)\vecx\), and \(HP_\pi-P_\pi G=0\) if and only if \(H[\pi(u),\pi(v)]=G[u,v]\) for all \(u,v\). If \(\pi\) is not an isomorphism, then the test value is the nonzero polynomial \(\sum_{u,v}(HP_\pi-P_\pi G)[u,v]\,z_V^{n(u-1)+v-1}\) of degree less than \(n^2\), which vanishes with probability less than \(n^2/p\). A union bound over at most \(2^B\) permutations completes the proof.
\end{proof}

\paragraph{Space and termination.}
We now bound the space in detail and show that the algorithm terminates.

\begin{lemma}
\label{lem:space}
    The sketches in~\Cref{tab:sketches} take \(O(nt)\) bits, the rest of the algorithm needs \(o(nt)\) bits, and the algorithm terminates on every random tape.
\end{lemma}

\begin{proof}
    By Bertrand's postulate, each field in~\Cref{tab:sketches} has at most twice the stated number of elements, which gives the stated bounds for the stored bits, the row fingerprints, and the verification vectors, since \(B=O(t)\). A restricted fingerprint of round \(i\) takes \(O(\lambda_i\log n)\) bits by the bound on \(|\calL(U,\lambda)|\). Since \(b_i\le 2b_{i-1}\), we have \(\lambda_i=O(n\log n/b_{i-1}+\log n)\), and since the sample sizes double from \(t\) until they reach \(m\), we obtain \(\sum_i\lambda_i=O(n\log n/t+n\log^2n/m+\log^2n)=O(\sqrt n)\). For each scale \(d\), the census stores \(O(tn\log n/\sqrt d)\) fingerprints, vertex labels, and masks of \(O(\log n)\) bits each, so it takes \(O(nt/\log^2n)\) bits in total, since \(\sum_{d\ge d_{\min}}d^{-1/2}=O(\log^{-4}n)\). The samples, the primes, and the field points take \(o(nt)\) bits, and processing an update needs \(O(t)\) bits of workspace, independently of the length of the stream.

    After the pass, the simulation stores the guesses, the colors, and the settled sets of the current sequence of guesses, where each color is represented by its rank among the at most \(2n\) colors in use. This takes \(O(Rn\log n)=O(n\log^2n)\) bits. All other computations are finite enumerations, arithmetic in the fields, and exact comparisons of rational numbers with \(O(n\log n)\) bits. For instance, \(f_C(u,S)\le\tau_c\) holds if and only if \(c^r\le 2^{\tau_c}\prod_ja_j(u,S)\), where \(r\) is the number of columns counted in the score and the product is over these columns. Each of these computations needs \(O(n\log n)\) bits of workspace, and the recomputation of removed edges has recursion depth at most \(R+1\), so the total workspace is \(O(n\log^2n)=o(nt)\).

    For termination, every uniformly random integer is drawn by rejection sampling with at most \(16\lceil\log n\rceil\) attempts, and the algorithm reports \textsc{No} if all attempts fail. Each attempt succeeds with probability at least \(1/2\), and the algorithm draws at most \(n^3\) integers, so this happens with probability at most \(n^{-13}\). Random sets and sequences are generated by partial Fisher--Yates shuffles, and the primes are found by exhaustive search. Since a graph stream is finite, all enumerations are finite, and the recursion depth is bounded, the algorithm terminates on every random tape.
\end{proof}

We are now ready to prove~\Cref{thm:upper}.

\begin{proof}[Proof of~\Cref{thm:upper}]
    By~\Cref{tab:sketches} and~\Cref{lem:space}, the algorithm uses \(O(nt)=O(n^{3/2}\log n)\) bits and terminates on every random tape. Consider the full list of candidates that the simulation would enumerate
    without consulting the verification test. This list is independent of
    $z_V$. The bound of~\Cref{lem:branch-count} applies to the simulation because
    it computes the charges from the class sizes in its own state. Hence
    the list contains at most $2^B$ candidates. By~\Cref{lem:verify},
    the probability that some candidate on the list that is not an isomorphism passes the test
    is at most $1/8$. In particular, if $G$ and $H$ are not isomorphic, the
    algorithm reports \textsc{No} with probability at least $7/8$.
    
    Now suppose that \(G\cong H\). Consider the events that \(Q\le B\), the conclusions of Lemmas~\ref{lem:diameter} and~\ref{lem:lists} hold, the random choices are generated successfully, and the decoder answers every request of the true branch correctly. For the last event, fix the samples and the census, which determine the requests of the true branch and their lists. Every round has at most \(2n\) requests to the restricted fingerprints, and there are at most \(2(R+1)n^2\) distinct requests to the row fingerprints, since a class of size \(c\) contributes at most \(c^2\) pairs of vertices even though many subsets are tested. By \Cref{lem:decoding} and the field sizes in~\Cref{tab:sketches}, all requests are answered correctly with probability \(1-o(1)\). Applying the union bound, we conclude that all events hold with probability at least \(5/6-o(1)\). On these events, an induction over the rounds shows that the simulation reproduces the true branch. Indeed, correct removed edges give correct residual fingerprints, and correct decodings give the correct colors, feasible subsets, and removed edges. 
    Thus, with probability at least $5/6-o(1)$, the full list contains the candidate of the true branch, which is an isomorphism and passes verification. If only isomorphisms pass verification, the first passing candidate is an isomorphism. By the union bound, the algorithm returns an isomorphism with probability at least $5/6-o(1)-1/8=17/24-o(1)>2/3$.
\end{proof}

\section*{Use of AI Tools}
The randomized single-pass algorithm was developed based on an initial approach proposed by OpenAI Astra-6.2. The authors independently verified the proofs and prepared the exposition. The authors take full responsibility for the correctness of the results.

\bibliographystyle{plainurl}
\bibliography{refs}

\end{document}